\pdfoutput=1
\documentclass[11pt,a4paper]{article}

\usepackage[a4paper,margin=1in]{geometry}
\usepackage{amsmath}
\usepackage{amsthm}
\usepackage[font=small,labelfont=bf,labelsep=period]{caption}
\usepackage{microtype}
\AddToHook{env/tabular/begin}{\microtypesetup{protrusion=false}}
\AddToHook{env/longtable/begin}{\microtypesetup{protrusion=false}}

\theoremstyle{plain}
\newtheorem{theorem}{Theorem}

\theoremstyle{definition}

\theoremstyle{remark}

\theoremstyle{plain}

\makeatletter
\def\@floatboxreset{\reset@font\small\@setminipage}
\def\institute#1{\gdef\@institute{#1}}
\let\@institute\@empty

\providecommand{\titlerunning}[1]{}
\providecommand{\authorrunning}[1]{}
\renewcommand{\maketitle}{\par\begingroup
  \renewcommand{\thefootnote}{\@fnsymbol\c@footnote}%
  \centering
  {\LARGE\bfseries\@title\par}\vskip 1.5em
  {\large\def\and{\unskip,\ }\@author\par}\vskip 0.75em
  {\small\@institute\par}\vskip 2em
  \thispagestyle{plain}\@thanks
  \endgroup
  \setcounter{footnote}{0}\global\let\@thanks\@empty}
\newcommand{\keywords}[1]{\par\addvspace\medskipamount
  {\noindent\textbf{Keywords:}\enspace\ignorespaces
   \def\and{\ifhmode\unskip\nobreak\fi\ $\cdot$\ }#1\par}}
\let\@lx@bibliography\thebibliography
\renewcommand{\thebibliography}[1]{\@lx@bibliography{#1}\raggedright
  \setlength{\itemsep}{0pt plus 1pt}}
\makeatother
   \newcommand{\figfull}{0.8\textwidth}
  \newcommand{\colscale}{0.95}
  \newcommand{\tablesep}{}%
\providecommand{\titlerunning}[1]{}
\providecommand{\authorrunning}[1]{}
\usepackage[T1]{fontenc}
\usepackage[utf8]{inputenc}
\usepackage{amsmath,amssymb}
\usepackage{array}
\usepackage{booktabs}
\usepackage{listings}
\usepackage{xcolor}
\usepackage{graphicx}
\usepackage{tikz}
\usetikzlibrary{positioning,arrows.meta}

\usepackage{needspace}
\usepackage{alltt}
\usepackage{newunicodechar}
\newunicodechar{‖}{\ensuremath{\Vert}}
\newunicodechar{σ}{\ensuremath{\sigma}}
\newunicodechar{θ}{\ensuremath{\theta}}
\newunicodechar{ξ}{\ensuremath{\xi}}
\newunicodechar{ω}{\ensuremath{\omega}}
\newunicodechar{μ}{\ensuremath{\mu}}
\newunicodechar{Ω}{\ensuremath{\Omega}}
\newunicodechar{ℕ}{\ensuremath{\mathbb{N}}}
\newunicodechar{ℝ}{\ensuremath{\mathbb{R}}}
\newunicodechar{≤}{\ensuremath{\le}}
\newunicodechar{→}{\ensuremath{\to}}
\newunicodechar{∀}{\ensuremath{\forall}}
\newunicodechar{√}{\ensuremath{\surd}}
\newunicodechar{∃}{\ensuremath{\exists}}
\newunicodechar{∧}{\ensuremath{\wedge}}
\newunicodechar{∈}{\ensuremath{\in}}
\usepackage{hyperref}
\usepackage{url}

\lstdefinelanguage{lean}{
  keywords={theorem,lemma,def,noncomputable,structure,instance,by,fun,let,
    have,show,with,match,if,then,else,import,open,namespace,end,variable,
    private,set_option,calc,induction,intro,exact,refine,obtain},
  sensitive=true,
  comment=[l]{--},
  morecomment=[s]{/-}{-/},
}
\newcommand{\Lean}{Lean~4}
\newcommand{\mathlib}{\textsf{Mathlib}}
\newcommand{\optlib}{\textsf{optlib}}
\newcommand{\leanfl}{\textsf{Lean4FL}}
\newcommand{\E}{\mathbb{E}}
\newcommand{\R}{\mathbb{R}}
\newcommand{\norm}[1]{\lVert #1\rVert}
\newcommand{\inner}[2]{\langle #1,\,#2\rangle}
\newcommand{\declbrk}{\textunderscore\allowbreak}
\newcommand{\decl}[1]{\texttt{\let\_\declbrk #1}}   %
\newcolumntype{L}[1]{>{\raggedright\arraybackslash}p{#1}}
\makeatletter
\newcommand{\captionhere}[2]{\def\@captype{#1}\caption{#2}}
\makeatother
\newcommand{\AFFIL}{Netaji Subhas University of Technology, New Delhi, India}

\providecommand*{\arxivB}{}
\providecommand*{\arxivC}{}
\providecommand{\companionauthors}[1]{\ifx#1\empty\ourname\else A.~Sharma, K.~Parewa, S.~Kumar\fi}
\providecommand{\companionyear}[1]{\expandafter\companionyearof#1\relax}
\def\companionyearof#1#2#3\relax{20#1#2}
\providecommand{\companionstatus}[2][Preprint]{\ifx#2\empty #1, 2026\else arXiv:#2, \companionyear{#2}\fi}

\newcommand{\ourname}{A.~Sharma, K.~Parewa, S.~Kumar%
}

\hypersetup{hidelinks,pdftitle={Mechanized Verification of Byzantine-Resilient Gradient Aggregation in Federated Learning}}
\hypersetup{pdfauthor={Anuj Sharma, Kunal Parewa, Suresh Kumar}}%
\begin{document}

\title{Mechanized Verification of Byzantine-Resilient
  Gradient Aggregation in Federated Learning}
\titlerunning{Mechanized Verification of Byzantine-Resilient Aggregation}
\author{Anuj Sharma \and Kunal Parewa \and Suresh Kumar}
  \authorrunning{A. Sharma et al.}
  \institute{\AFFIL%
}
\date{}
\maketitle

\begin{abstract}
Byzantine-robust aggregation rules such as Krum, the geometric median, the
coordinatewise trimmed mean, Bulyan and centered clipping are the standard defense
against faulty or malicious clients in federated learning. Only some of their
guarantees have been machine-checked. We present
\leanfl{}, a formalization of these guarantees in \Lean{}, built on \mathlib{} and
\optlib{}. For each rule we prove
a per-round error bound that holds for arbitrary Byzantine submissions, and one master
theorem turns every such bound that is uniform in the round (all but centered clipping's)
into geometric convergence to a
noise ball. Two bounds avoid common restrictions. With $f$ of $n$ clients
Byzantine, Krum's error is bounded under $2f+2\le n$ wherever the
attackers place their vectors, and the trimmed mean's error is at most
$\min(\sqrt d,\,n/(n-2f))$ times the honest spread, so it does not grow with the
dimension~$d$. For random honest gradients we prove an end-to-end result: if honest clients
report the true gradient plus $\sigma^2$-sub-Gaussian noise and Byzantine clients adapt to the
run, possibly seeing that noise, the convergence bound for honest spread $r$ holds after $T$
rounds with probability at least $1-2dnT e^{-r^2/(2d\sigma^2)}$. An audit of every declaration
finds no \texttt{sorry} and only \Lean{}'s three standard axioms. Writing the specifications exposed statements that
look right and are not, including a Robbins--Siegmund recurrence that \mathlib{}'s
conventions satisfy vacuously; two counterexamples are \Lean{} theorems.
Attack experiments (ALIE, inner-product manipulation, a worst-case search) stay
within every proved per-round bound.
\end{abstract}

\section{Introduction}\label{sec:intro}

Federated learning (FL) trains a shared model across clients that never
reveal their data. In each round the clients submit gradient estimates and a
server aggregates them. Since any client may be compromised, robust FL
replaces the plain mean with a Byzantine-robust aggregation rule: Krum~\cite{blanchard2017krum}, the geometric
median~\cite{pillutla2019rfa,minsker2015geometric}, the coordinatewise trimmed
mean~\cite{yin2018byzantine}, Bulyan~\cite{elmhamdi2018hidden} or centered
clipping~\cite{karimireddy2021learning}. Each comes with a robustness bound
(the aggregate lies close to the honest gradient) and a convergence theorem,
and the FL-security literature cites these results as black boxes.

These guarantees were proved on paper. Concurrently with and independently of our work,
other \Lean{} projects mechanized parts of this theory in 2026 (Section~\ref{sec:related});
none proves error bounds for all five rules, and we found no mechanized bound for Bulyan or for
centered clipping with Byzantine clients. In robustness theorems it is easy to get
a constant, a quantifier order or a degenerate case wrong, and it is just as easy
to read a condition proved for one property as if it guaranteed another. Krum's
classical condition $2f+2<n$ on $f$ Byzantine clients among $n$, for example, yields a statistical
form of resilience,
yet it does not stop Krum from returning an attacker's vector
(Section~\ref{sec:krum}). Mechanization forces such readings into the open. It also
brings pitfalls of its own, such as the value that \mathlib{} assigns to the
conditional expectation of a function that is not integrable
(Section~\ref{sec:lessons}).

\Needspace*{6\baselineskip}
\paragraph{Contributions.}
\begin{enumerate}
\item \textbf{Verified per-round guarantees for five aggregation rules}
  (Section~\ref{sec:aggregators}, Table~\ref{tab:aggregators}). Each holds for
  arbitrary Byzantine submissions. Two avoid restrictions of common statements:
  Krum's error is bounded under $2f+2\le n$ without any separation between attackers
  and honest clients, and the trimmed mean's error is at most
  $\min(\sqrt d,n/(n-2f))$ times the honest spread, removing the dimension. The geometric-median bound covers
  every input, including collinear and one-dimensional data.
\item \textbf{One convergence argument} (Section~\ref{sec:arch}). A
  master theorem turns any per-round error bound that holds in every round into geometric
  convergence of the FL execution (for four of the five rules), with a finite-horizon variant and a companion under the
  Polyak--\L{}ojasiewicz inequality.
\item \textbf{End-to-end convergence with random honest gradients}
  (Section~\ref{sec:random}). With sub-Gaussian honest noise and an adaptive adversary
  that may observe that noise, the convergence bound holds with explicit high
  probability. The proof connects the concentration library to the FL theorems.
\item \textbf{Specification pitfalls, with \Lean{} evidence} (Section~\ref{sec:lessons}).
  Several natural statements are false or vacuous; we give each its counterexample,
  two of them as \Lean{} theorems, and the statement proved instead.
\item \textbf{A trust and fidelity artifact} (Sections~\ref{sec:extraction}
  and~\ref{sec:eval}). A whole-library axiom audit, a file that restates the central
  claims and closes them with the library theorems, witnesses showing that the
  hypotheses of the headline theorems can be met, an exact rational extraction of the
  trimmed mean, and attack experiments measured against the proved bounds
  (Section~\ref{sec:sim}).
\end{enumerate}

\paragraph{Scope.} The library also contains a formalization of the geometric median
and Weiszfeld's algorithm, a general Robbins--Siegmund theorem and a concentration
toolkit~\cite{leanfl-math}, and minimax lower bounds~\cite{leanfl-lecam}. Those parts
are described elsewhere and used here only as dependencies. Of the 449 theorems in the
library, the 128 in the modules described here are the subject of this paper. The \Lean{} development will be made publicly available.

\section{Background}\label{sec:background}

\paragraph{Lean, Mathlib, optlib.}
\leanfl{} is pinned to \texttt{leanprover\slash lean4:v4.13.0}~\cite{demoura2021lean4},
with the matching \mathlib{}~\cite{mathlib2020} arriving through \optlib{}~\cite{optlib2025}.
\mathlib{} provides $\R^d$ as \texttt{EuclideanSpace}, gradients
(\decl{HasGradientAt}), strong convexity (\decl{StrongConvexOn}), filtrations,
conditional expectation and the moment-generating-function tools. \optlib{}, an
actively maintained \Lean{} optimization library, supplies the descent lemma for
$L$-smooth functions, the first-order bound for strongly convex ones and subgradient
calculus. We reuse what the two libraries provide and do not prove it again.

\paragraph{The FL setting.}
There are $n$ clients, at most $f$ of them Byzantine. In round $t$ each client $i$
submits a vector $\mathrm{oracle}_t(i)\in\R^d$: honest clients submit gradient
estimates, Byzantine clients may submit anything. The server holds a model
$\theta_t$ and updates $\theta_{t+1}=\theta_t-\eta\,A(\mathrm{oracle}_t)$ for an
aggregation rule $A$. Each round is one aggregated gradient step; local-update schemes
such as FedAvg, which Pillutla et al.~\cite{pillutla2019rfa} analyze, are out of scope.
Unless stated otherwise the loss $F$ is $\mu$-strongly convex with $L$-Lipschitz gradient
and minimizer $x^\ast$, and $\eta=1/L$.

\paragraph{The adversary.} The deterministic theorems quantify over every submission
sequence that meets their per-round hypotheses on the honest clients. Since the honest
hypotheses refer to the current model $\theta_t$, which depends on all earlier
submissions, the Byzantine submissions may depend on the whole history: the
adversary is adaptive. In the high-probability theorem of Section~\ref{sec:random}
it is also omniscient, a function of the round, the current model and the entire
random outcome. What adapts is the values: the set of Byzantine clients is fixed for the
whole run (static corruption). We use both fault models of the literature: in the
\emph{replacement} model the Byzantine clients are among the $n$, in the
\emph{append} model $f$ Byzantine points join $n_h$ honest ones (the geometric median).

\section{The execution model and the master theorem}\label{sec:arch}

\begin{figure}[tbp]
\centering
\begin{tikzpicture}[font=\scriptsize, node distance=4mm and 5mm,
  box/.style={draw=black!45, rounded corners=1.5pt, align=center, inner sep=3pt,
    minimum height=8mm, text width=36mm},
  arr/.style={-{Stealth[length=1.8mm]}, black!60}]
\node[box] (model) {\textbf{Execution model}\\ \decl{flExecution}, resilience\\ predicates};
\node[box, right=of model] (agg) {\textbf{Aggregation rules}\\ Krum, geometric median,\\ trimmed mean, Bulyan,\\ clipping: bound $B$};
\node[box, below=of agg] (conv) {\textbf{Convergence}\\ master theorem,\\ finite horizon, PL,\\ high probability, a.s.};
\node[box, below=of model, draw=black!30, dashed, text=black!70] (pre) {\textbf{Mathematics}\\ geometric median,\\ concentration~\cite{leanfl-math}};
\node[box, below=of conv] (ext) {\textbf{Extraction}\\ rational kernels,\\ refinement proofs};
\draw[arr] (model) -- (agg);
\draw[arr] (agg) -- (conv);
\draw[arr, dashed] (pre) -- (conv);
\draw[arr, dashed] (pre) -- (agg);
\draw[arr] (agg.east) to[out=-30,in=30] (ext.east);
\end{tikzpicture}
\caption{Module structure. Arrows go from a module to the modules that build on it.
The rules reach the convergence layer only through their per-round error bounds $B$,
so the convergence argument is written once for all of them. Dashed: dependencies
described elsewhere~\cite{leanfl-math}.}
\label{fig:arch}
\end{figure}
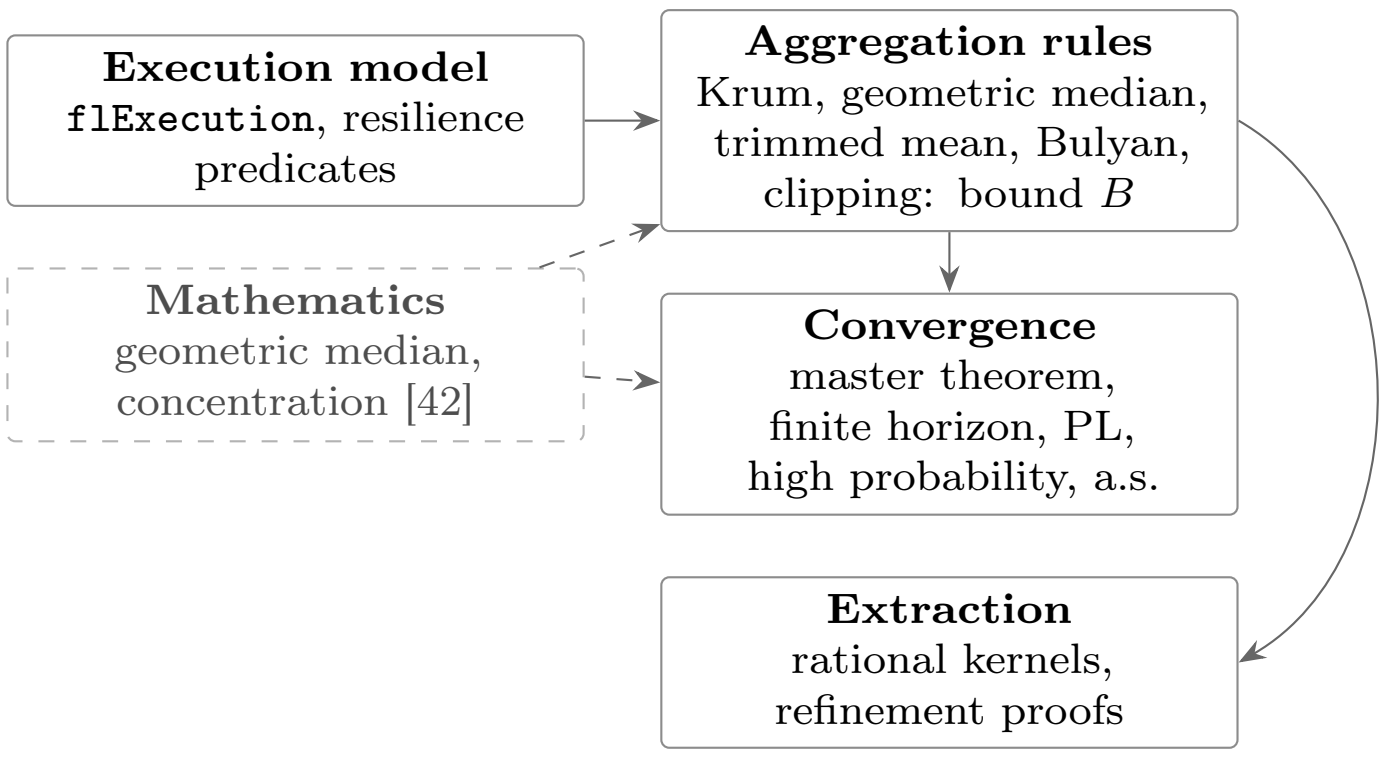

Figure~\ref{fig:arch} shows how the library is organized. An
\decl{AggregationRule n d} is any function $(\mathrm{Fin}\,n\to\R^d)\to\R^d$, and
\decl{flExecution} runs the update above for a given rule, step and submission
sequence. Two reduction lemmas without analytic assumptions link it to optimization:
with exact aggregation the execution is gradient descent
(\decl{flExecution\_theta\_eq\_gd}), and with any aggregation it is SGD driven by a
round-indexed oracle (\decl{flExecution\_theta\_eq\_sgd}).

\begin{theorem}[\decl{flExecution\_robust\_convergence}]\label{thm:master}
Let $F$ be $\mu$-strongly convex with $L$-Lipschitz gradient, minimized at $x^\ast$,
and let the step be $1/L$. If the aggregation error satisfies
$\norm{A(\mathrm{oracle}_t)-\nabla F(\theta_t)}\le B$ along the trajectory, then for all $T$
\[
\norm{\theta_T - x^\ast} \;\le\;
\Bigl(\sqrt{1-\tfrac{\mu}{L}}\Bigr)^{T}\norm{\theta_0 - x^\ast}
\;+\; \frac{B/L}{1-\sqrt{1-\mu/L}}.
\]
\end{theorem}

\noindent The Byzantine-tolerance content of each rule is therefore its bound $B$, and
the convergence argument is checked once. The hypothesis is needed only along the
trajectory, which is what the closed-loop results of Section~\ref{sec:random} use; a
finite-horizon version, \decl{flExecution\_robust\_convergence\_upto}, needs it only for
$t<T$. The rate is $\sqrt{1-\mu/L}$ because our one-step lemma, derived from
\optlib{}'s strong-convexity bounds, contracts the \emph{squared} distance by $1-\mu/L$; the
gradient step at $1/L$ in fact contracts the distance itself by $1-\mu/L$, and proving that
sharper rate would change only constants.

Two remarks on the form of the bound. First, the squared guarantee that papers
usually state, $\norm{\theta_T-x^\ast}^2\le(1-\mu/L)^T\norm{\theta_0-x^\ast}^2+\mathrm{floor}$
with the in-expectation floor, is false pathwise: with $\xi_t$ the aggregation error, expanding
one step leaves the cross term $-2\eta\inner{\theta_t-\eta\nabla F(\theta_t)-x^\ast}{\xi_t}$, which
vanishes only in expectation. Our
deterministic statements are the pathwise form above and its literal square. Second,
the Byzantine part of the argument does not use convexity. Only the last step does,
and we also prove it under the Polyak--\L{}ojasiewicz (PL) inequality
$\norm{\nabla F(x)}^2\ge2\mu(F(x)-F^\ast)$, $F^\ast=\min F$, for which the cross terms at step $1/L$
cancel exactly (\decl{flExecution\_pl\_convergence\_tight}):
\[
  F(\theta_T)-F^\ast\;\le\;\Bigl(1-\tfrac{\mu}{L}\Bigr)^{T}\bigl(F(\theta_0)-F^\ast\bigr)
  +\frac{B^2}{2\mu}.
\]
A PL function may have many minimizers, so this is a function-value companion rather
than a strengthening of Theorem~\ref{thm:master}. It covers the strongly convex losses of that
theorem, which satisfy the PL inequality (\decl{strongConvex\_satisfies\_pl}).

\section{Five aggregation rules}\label{sec:aggregators}

Table~\ref{tab:aggregators} lists the rules, the condition on $f$, the per-round
error bound and the \Lean{} theorems. In every row but centered clipping the honest submissions are within $r$
of the true gradient, and in every row the Byzantine submissions are arbitrary.

\begin{table}[tbp]
\centering
\caption{Per-round guarantees. Honest submissions lie within $r$ of the true gradient
$g$ (for centered clipping: within $\tau$ of the center $c$, with the error measured to the
honest mean $m$); Byzantine submissions are arbitrary. For the geometric median, $\delta_m$
bounds the distance from $g$ of some honest median. All theorems are proved in \Lean{}; the
FL theorem of each row but the last is Theorem~\ref{thm:master} with that $B$.}
\label{tab:aggregators}
\small\tablesep
\begin{tabular}{@{}>{\raggedright\arraybackslash}p{\colscale\dimexpr0.17\textwidth\relax}>{\raggedright\arraybackslash}p{\colscale\dimexpr0.17\textwidth\relax}>{\raggedright\arraybackslash}p{\colscale\dimexpr0.27\textwidth\relax}>{\raggedright\arraybackslash}p{\colscale\dimexpr0.34\textwidth\relax}@{}}
\toprule
Rule & Condition & Error bound $B$ & Lean theorem \\
\midrule
Krum & $2f+2\le n$ & $\bigl(1+2\sqrt{\tfrac{n-f-2}{n-2f-1}}\bigr)r$ &
  \decl{krum\_fl\_convergence\_counting} \\
Trimmed mean & $2f<n$ & $\min\bigl(\sqrt d,\tfrac{n}{n-2f}\bigr)r$ &
  \decl{trimmedMean\_fl\_convergence\_dimfree} \\
Geometric median & $f<n_h$ (append) & $\tfrac{2n_h}{n_h-f}r+\delta_m$ &
  \decl{geomMedian\_fl\_convergence\_appended} \\
Bulyan\newline (single pass) & $4f<n$ & $\sqrt d\,r$ & \decl{bulyan\_fl\_convergence} \\
Centered clipping & per round & $\tfrac{f}{n}(\norm{c-m}+\tau)$ to the honest mean $m$ &
  \decl{centeredClip\_error\_bound}\newline (no FL theorem) \\
\bottomrule
\end{tabular}
\end{table}

\subsection{Krum}\label{sec:krum}
Krum scores each submission by the sum of squared distances to its $n-f-2$ nearest
neighbors and returns the submission with the lowest score. Two properties are worth
separating: \emph{honest selection} (Krum returns an honest vector) and \emph{bounded
error} (Krum returns a vector close to the honest ones). Convergence needs only the
second.

\paragraph{Bounded error without separation.} Suppose the honest vectors are pairwise
within $\delta_c$ and each is within $\delta_t$ of the target, and $2f+2\le n$. If Krum
returns a Byzantine vector $b$, then at least $n-2f-1$ of its $n-f-2$ nearest neighbors
are honest, and its score is at most that of an honest client, which is at most
$(n-f-2)\delta_c^2$. The honest neighbor $h$ closest to $b$ therefore satisfies
$(n-2f-1)\norm{b-h}^2\le(n-f-2)\delta_c^2$, and
\[
\norm{\mathrm{Krum}-\text{target}}\;\le\;\sqrt{\tfrac{n-f-2}{n-2f-1}}\,\delta_c+\delta_t
\qquad(\decl{krum\_error\_counting'}).
\]
No hypothesis constrains the Byzantine vectors, so the bound covers attacks that place
them inside or next to the honest cluster. With honest vectors within $r$ of the true
gradient ($\delta_c=2r$, $\delta_t=r$) this is the bound of Table~\ref{tab:aggregators}.
The constant is below $5$ exactly when $7f+2<3n$ (\decl{counting\_const\_lt\_two\_iff}),
the threshold that reappears below.

\begin{figure}[tbp]
\centering
\includegraphics{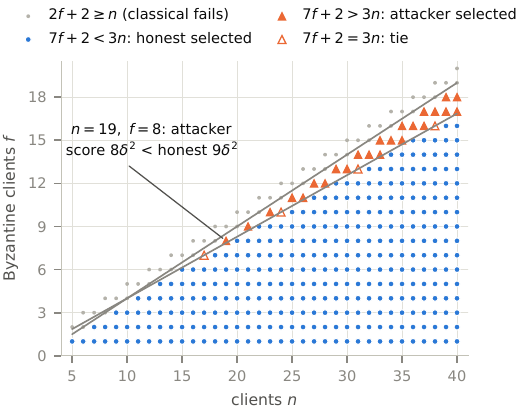}
\caption{Honest selection by Krum on the $(n,f)$ grid under the separation hypothesis.
At the orange markers $2f+2<n$ holds, yet the co-located attack of the simplex
construction is selected (filled) or ties (hollow). At the blue markers $7f+2<3n$ holds
and Krum provably selects an honest vector. The bounded-error theorem needs neither
separation nor $7f+2<3n$.}
\label{fig:krum}
\end{figure}

\paragraph{Honest selection needs more.} Under $2f+2<n$ Krum can return an attacker's
vector even when every attacker is far from the honest cluster. Take $n=19$ and $f=8$, so
each score sums $9$ squared distances. If all Byzantine clients submit one vector at
distance $2\delta$ from a cluster of honest vectors pairwise $\delta$ apart, each scores
$8\delta^2$ (seven co-located partners and two honest neighbors), while an honest client
can score $9\delta^2$. Co-located attackers add nothing to each other's scores. If, for some
$\delta>0$, the honest vectors are pairwise within $\delta$ and every Byzantine vector is at
least $2\delta$ from every honest one, Krum selects an honest vector when $7f+2<3n$
(\decl{krum\_selects\_honest}), and on paper the threshold cannot be
lowered under that separation hypothesis: with the honest vectors at the vertices of a
regular simplex of side $\delta$ (which needs $d\ge n-f$) and the attackers co-located at
distance $2\delta$ from every vertex, the two counting bounds are attained
(Fig.~\ref{fig:krum}). The threshold depends on the separation factor $2$, so it is a
property of this hypothesis, not of Krum. Blanchard et al.~\cite{blanchard2017krum}
claim neither property; they prove an angle condition on Krum's expected output for i.i.d.\ honest
gradients, which our configuration does not contradict.

\subsection{Coordinatewise trimmed mean}
The rule sorts each coordinate (\mathlib{}'s \decl{Tuple.sort}) and averages the middle
$n-2f$ values. Pigeonhole lemmas show that when $2f<n$ every surviving order statistic
lies between two honest values, so the trimmed mean lies in every interval containing all
honest values (\decl{trimmedMeanScalar\_mem\_Icc}), which gives the
familiar bound $\sqrt d\,r$: each coordinate errs by at most $r$, and the Euclidean norm
collects $\sqrt d$ of them. The factor $\sqrt d$ comes from that last step, not from the
rule. Per coordinate, with $H$ the set of honest clients, the trimmed mean deviates from any
reference value $c$ by at most the honest absolute deviations averaged over the kept slots,
\[
\bigl|\mathrm{TM}(x)-c\bigr|\;\le\;\frac{1}{n-2f}\sum_{i\in H}|x_i-c|
\qquad(\decl{trimmedMeanScalar\_sub\_abs\_le}).
\]
To prove it we enumerate the sorted positions that carry honest values in increasing
order, $q_0<q_1<\cdots$. Each kept position $f+t$ satisfies $q_t\le f+t\le q_{f+t}$, so
the value there is bounded above by the honest value at $q_{f+t}$ and below by the one at
$q_t$. Both maps are injective, which bounds the sum of the kept deviations by the honest
positive and negative parts. Summing over coordinates with Minkowski's inequality gives
$\norm{\mathrm{TM}-g}\le\frac{|H|}{n-2f}\,r\le\frac{n}{n-2f}\,r$
(\decl{trimmedMeanRule\_error\_bound\_dimfree}), and with the classical bound,
$\min(\sqrt d,\frac{n}{n-2f})\,r$. At $n=100$ and $f=10$ the constant is $1.25$ instead of
$\sqrt d$. The trimmed mean also meets the radius-restricted resilience predicate of
Section~\ref{sec:lessons} (\decl{trimmedMean\_isByzantineResilientWithin}).

\subsection{Geometric median}
The geometric median minimizes $Q(x)=\sum_i\norm{x-p_i}$. Its theory (existence,
uniqueness for non-collinear data, first-order conditions, Minsker's constants and
Weiszfeld's iteration) is formalized as part of the library's mathematics and described
elsewhere~\cite{leanfl-math}. As an aggregation rule for $n\ge2$ clients it returns a minimizer of
$Q$ on every input (\decl{geomMedianRule\_isMinOn}); a minimizer always exists, and is unique
when the data are not collinear. The robustness bound holds for arbitrary minimizers:
if $n_h$ honest points lie within $R$ of a center and $f<n_h$ Byzantine points are added,
any minimizer of the combined objective is within $\frac{2n_h}{n_h-f}R$ of any minimizer
of the honest objective (\decl{geomMedian\_breakdown\_of\_isMinOn}). The proof uses only
minimality and the triangle inequality. With an honest median within $\delta_m$ of the
true gradient this gives the bound of Table~\ref{tab:aggregators}, with no collinearity
hypothesis, so it covers $d=1$ and coinciding honest gradients. The constant
$\frac{2(1-\alpha)}{1-2\alpha}$, $\alpha=f/n$, is Minsker's Banach-space constant, and it
cannot be replaced by one that tends to zero with $\alpha$~\cite{leanfl-math}.

\subsection{Bulyan}
Bulyan selects $n-2f$ submissions using Krum and then averages them robustly. We verify
a single-pass variant that ranks all submissions once by Krum score and applies the plain
coordinatewise trimmed mean to the best $n-2f$, under $4f<n$. The proof of the bound
(\decl{bulyanRule\_error\_bound}, $B=\sqrt d\,r$) uses only that the selection is injective
(\decl{bulyanSelect\_injective}), so at most $f$ survivors are Byzantine; the same argument
applies to \emph{any} injective choice of $n-2f$ submissions. It therefore certifies the composition
of a selection with the trimmed mean, not a property of Krum's ranking. Bulyan's purpose,
defeating attacks that exploit high dimension by combining an $\ell^2$ selection with a
coordinatewise rule, is not captured, and the original iterated variant is not verified.

\subsection{Centered clipping}
Centered clipping shifts each submission by a center $c$, clips it to the ball of radius
$\tau$ (\decl{clipToBall}) and averages. If every honest submission is within $\tau$ of
$c$, so that honest vectors are not clipped, the aggregate deviates from the honest mean
$m$ by at most the Byzantine fraction times $\norm{c-m}+\tau$, for arbitrary Byzantine
vectors (\decl{centeredClip\_error\_bound}). Karimireddy et
al.~\cite{karimireddy2021learning} take the previous aggregate as the center. Iterating
the bound for $2f<n$, if the honest vectors stay within $R$ of their mean, the mean moves by at
most $\Delta$ per round and the initial center is within $E+\Delta$ of the first honest mean,
the error is at most $E=\frac{f(R+2\Delta)}{n-2f}$ in every round with $\tau=R+\Delta+E$
(\decl{ccPrev\_error\_le}). This bound is not enough for an FL convergence theorem: at step
$1/L$ the honest mean moves by roughly the size of the gradient, so $\Delta$ is large far from the optimum, and the per-round
bound alone gives no useful floor; the experiment of Section~\ref{sec:sim} shows the
history-centered rule failing to converge with a fixed $\tau$. Karimireddy et al.\ analyze
a momentum-based center whose drift is controlled by the trajectory; mechanizing that
coupled analysis is future work.

\section{Random honest gradients}\label{sec:random}

The theorems so far take deterministic per-round radii as hypotheses. Here the honest
gradients are random. Fix a probability space $(\Omega,\mathbb P)$. In round $t$, with current
model $\theta_t$, honest client $i$ submits $\nabla F(\theta_t)+\xi_{t,i}(\omega)$, and the
Byzantine clients submit $\mathrm{adv}(t,\theta_t,\omega)$, an arbitrary function of the
round, the current model and the whole random outcome. The model is then updated
(\decl{trajectory}). This closed loop is an instance of \decl{flExecution} whose
submission sequence queries the current model (\decl{flExecution\_closedLoop}).

\begin{theorem}[\decl{trimmedMean\_fl\_whp\_event}, \decl{krum\_fl\_whp\_event}]\label{thm:whp}
Suppose every honest noise vector $\xi_{t,i}$ is measurable and each of its coordinates is
$\sigma^2$-sub-Gaussian with finite exponential moments ($\sigma^2>0$, $d\ge1$). Then for
every adversary, every $r>0$ and every $T$, on a measurable event of probability at least
\[
  1-2dnT\,e^{-r^2/(2d\sigma^2)},
\]
the closed-loop model satisfies the bound of Theorem~\ref{thm:master} at round $T$ with
$B=\min(\sqrt d,\frac{n}{n-2f})r$ for the trimmed mean ($2f<n$) and
$B=(1+2\sqrt{\frac{n-f-2}{n-2f-1}})r$ for Krum ($2f+2\le n$).
\end{theorem}

\Needspace{20\baselineskip}
\noindent In \Lean{}, the generic form reads as follows. Here \texttt{m}, \texttt{l}, \texttt{f'}
and \texttt{xm} stand for $\mu$, $L$, $\nabla F$ and $x^\ast$; the \texttt{μ} of the listing is
the probability measure. Elided are the hypotheses on the loss, $\sigma^2,r,d>0$, and the finite exponential
moments, needed since \mathlib{}'s \texttt{mgf} is $0$ where they are infinite.\par
\begin{footnotesize}\begin{alltt}
\textbf{theorem} fl_whp_subgaussian_event
  (μ : Measure Ω) [IsProbabilityMeasure μ]
  (A : AggregationRule n d) (env : ByzantineEnv n f) ...
  (B : ℝ) (hB : 0 ≤ B)
  (hrule : ∀ subs g, (∀ i, env.isHonest i = true →
     ‖subs i - g‖ ≤ r) → ‖A subs - g‖ ≤ B)
  (ξ : ℕ → Fin n → Ω → Gradient d)
  (adv : ℕ → Gradient d → Ω → Fin n → Gradient d)
  (hmeas : ∀ t i, env.isHonest i = true → Measurable (ξ t i))
  (hsg : ∀ t i, env.isHonest i = true → ∀ k,
     HasSubgaussianMGF (fun ω => ξ t i ω k) σ2 μ) ...
  (θ0 : Gradient d) (T : ℕ) :
  ∃ G : Set Ω, MeasurableSet G ∧
    1 - (T * n) * ENNReal.ofReal (2 * d * Real.exp (-r^2 / (2 * d * σ2)))
      ≤ μ G ∧
    ∀ ω ∈ G, ‖trajectory A (1/l) θ0 (submissions env f' ξ adv ω) T - xm‖
      ≤ √(1 - m/l)^T * ‖θ0 - xm‖ + (1/l) * B / (1 - √(1 - m/l))
\end{alltt}\end{footnotesize}
\noindent The adversary \texttt{adv} receives the round, the current model and the outcome
\texttt{ω}, so it may depend on all of the honest noise.

Choosing $r=\sigma\sqrt{2d\log(2dnT/\delta)}$ makes the failure probability at
most $\delta$. The proof has three parts. (i) If every honest noise vector up to round $T$
has norm at most $r$, the per-round bound of the rule holds in every round $t<T$, and the
finite-horizon master theorem applies pathwise, for any adversary
(\decl{bound\_of\_noise\_le}). (ii) A union bound over the $T$ rounds and the honest clients
bounds the probability that some noise vector exceeds $r$ (\decl{prob\_bound\_ge}). (iii) A
vector whose coordinates are all at most $r/\sqrt d$ in absolute value has norm at most $r$, so each
probability in the union is at most $2d\,e^{-r^2/(2d\sigma^2)}$ by the Chernoff bound for
sub-Gaussian variables in the library's concentration layer
(\decl{tail\_norm\_le\_of\_subgaussian}). Two features of the argument matter for a proof
assistant. No independence between clients or rounds is needed, and no measurability of
the trajectory or of the rule either: the measurable event is the good event (all honest
noise small), measurable because the noise is, and part (i) shows that the bound holds on
it. The generic statement, \decl{fl\_whp\_subgaussian\_event}, takes any rule with a
per-round guarantee.

\paragraph{Almost-sure convergence.} For vanishing perturbations the library also proves
almost-sure convergence for the trimmed mean, Bulyan, Krum ($2f+2\le n$) and the geometric
median (\decl{trimmedMean\_fl\_as\_convergence}, \decl{bulyan\_fl\_as\_convergence},
\decl{krum\_fl\_as\_convergence\_counting}, \decl{geomMedian\_fl\_as\_convergence}), by a
reduction to Byzantine SGD (\decl{sgd\_as\_convergence\_byzantine}) built on the
Robbins--Siegmund theorem~\cite{leanfl-math}. They assume every honest report within a
deterministic radius $R_n$, $\sum_n R_n^2<\infty$, of one common stochastic gradient, so
per-client noise must vanish; the geometric-median corollary also assumes non-collinear
honest reports in every round and outcome (for measurability), hence $d\ge2$. The
centered-clipping instance (\decl{centeredClip\_fl\_as\_convergence}) assumes a center that
already tracks the stochastic gradient, so it holds for any submissions (the pitfall of
Table~\ref{tab:pitfalls}) and is not a robustness result. Under the hypotheses of these
corollaries (constant step and summable perturbation energy), almost-sure convergence also
follows pathwise from the deterministic recursion, so they do not need martingale arguments.
The regime in which martingale arguments are essential, decreasing steps with persistent noise,
is covered for plain SGD~\cite{leanfl-math} but not yet for Byzantine aggregation.

\section{Specification pitfalls}\label{sec:lessons}

Writing the specifications exposed statements that look right and are not
(Table~\ref{tab:pitfalls}). We describe the three with the widest lessons.

\begin{table}[tbp]
\centering
\caption{Statements that are false or vacuous, with their counterexample and the
statement proved instead. ``Lean'' marks counterexamples that are \Lean{} theorems.}
\label{tab:pitfalls}
\footnotesize\tablesep
\begin{tabular}{@{}>{\raggedright\arraybackslash}p{0.27\textwidth}>{\raggedright\arraybackslash}p{0.37\textwidth}>{\raggedright\arraybackslash}p{0.30\textwidth}@{}}
\toprule
Statement & Counterexample & Proved instead \\
\midrule
Robbins--Siegmund without integrability & $X_n=(n+1)/\omega$ on $(0,1]$ satisfies the
recurrence vacuously and diverges (Lean) & the theorem with integrable $X_n$, or with
the recurrence in integral form~\cite{leanfl-math} \\
\addlinespace
The aggregate is within $\varepsilon$ of the honest mean on all inputs & one input,
two honest means: no rule satisfies it (Lean) & the radius-restricted predicate, met by
the trimmed mean \\
\addlinespace
Krum selects an honest vector if $2f+2<n$ & $n{=}19$, $f{=}8$: co-located attackers
score $8\delta^2<9\delta^2$ & bounded error under $2f+2\le n$; selection under
separation and $7f+2<3n$ \\
\addlinespace
A rule given by a partial definition, totalized arbitrarily & a geometric-median rule
returning $0$ on collinear inputs freezes the run when all clients agree & the rule
returns a minimizer on every input \\
\addlinespace
A clipping theorem with a fixed center and a drift hypothesis & the hypothesis forces
$\norm c\le\tau$ and, with strong convexity, implies the conclusion for any submissions &
the per-round bound \decl{centeredClip\_error\_bound} \\
\addlinespace
Sharp in-expectation floors stated pathwise & the cross term vanishes only in
expectation & pathwise forms and a.s.\ theorems \\
\bottomrule
\end{tabular}
\end{table}

\paragraph{A pitfall that exists only in formal mathematics.} In \mathlib{}, conditional
expectation is a total operator: $\E[g\mid\mathcal F]=0$ whenever $g$ is not integrable.
The Robbins--Siegmund recurrence $\E[X_{n+1}\mid\mathcal F_n]\le(1+A_n)X_n-B_n+C_n$ stated
without integrability hypotheses can therefore hold vacuously. We prove this
(\decl{robbins\_siegmund\_fails\_without\_integrability}): on $(0,1]$ with Lebesgue measure
and the constant filtration, $X_n(\omega)=(n+1)/\omega$ is non-negative and never
integrable, so $\E[X_{n+1}\mid\mathcal F_n]=0\le X_n$, yet $X_n\to\infty$ almost surely. On
paper the problem does not arise, because the conditional expectation of a non-negative
variable is defined with values in $[0,\infty]$. A formal statement about conditional
expectations without explicit integrability hypotheses deserves suspicion.

\paragraph{A resilience predicate that no rule satisfies.} A first definition of
$(f,\varepsilon)$-resilience required the aggregate to be within $\varepsilon$ of the
honest mean for every choice of honest and Byzantine inputs. No rule satisfies it, for any
$\varepsilon$, once $d,f\ge1$ and $n\ge2$ (\decl{not\_isByzantineResilient}). The obstruction
is identifiability: if client $j$ reports $v$ and every other client reports $0$, the honest
mean is $v/n$ when nobody is Byzantine and $0$ when $j$ is, while the rule sees one input.
Established notions avoid this: Blanchard et al.'s resilience is statistical, and the
$(f,\kappa)$-robustness of Allouah et al.~\cite{allouah2023mixing} is relative to the honest
variance. Our repair, \decl{IsByzantineResilientWithin}, asks for the guarantee only when the
honest inputs lie within $R$ of their mean.
The same obstruction surfaced independently in \textsf{formal\_podc}~\cite{formalpodc2026}: required
uniformly over all admissible cost functions, a notion of resilience from distributed
optimization~\cite{liu2021approximate} is met by no deterministic algorithm once $1\le f<n$.
\emph{Lesson:} check identifiability before
proving anything about a predicate whose honest inputs are unconstrained.

\paragraph{Totalization and redundant hypotheses.} Partial definitions must be totalized
before \Lean{} accepts them, and the choice matters. An early version of the
geometric-median rule returned $0$ when the inputs were collinear, the case in which the
minimizer may not be unique; the FL execution with that rule never moves when all clients
submit the same vector, and in one dimension it is useless. Since a minimizer always
exists, the rule now returns one on every input. Its robustness theorem had also carried a
non-collinearity hypothesis on the combined data, which follows from the one on the honest
data and turned out not to be needed at all. \emph{Lesson:} test each theorem on
degenerate inputs, and check which hypotheses its proof actually uses.

\section{Proof engineering}\label{sec:engineering}

\paragraph{Finite structure for measurability.} The almost-sure corollaries need the
aggregate to be a measurable function of the submissions. For Krum the score is a sum over
the $k$ nearest neighbors, a set that depends on the data. The key identity is that this
sum equals the minimum, over all $k$-subsets of the other clients, of the subset sum of
squared distances (\decl{krumScore\_eq\_inf'}). The index set is then fixed, so the score is
a finite infimum of measurable functions. For Bulyan the fibers of the Krum-score
\emph{argsort} are finite Boolean combinations of score comparisons, and for the geometric
median the minimizer is continuous at every non-collinear configuration, which gives
measurability on that set without any measurability of the collinear set.

\paragraph{Probability without measurability.} The high-probability theorem never proves
that the trajectory is measurable. It shows deterministically that the target bound holds on
the good event (all noise small), which is measurable because the noise is, and bounds the
good event's probability using only monotonicity and subadditivity. Measurability of the
closed-loop trajectory under an omniscient adversary would be a separate burden for every
rule; the inclusion argument avoids it. (A first version bounded $\mathbb P$ of the target set,
which need not be measurable when the rule is not; $\mathbb P$ of it is then an outer measure.)

\paragraph{Enumerating honest positions.} The dimension-free trimmed-mean bound needs the
order statistics of the honest values, which a sort of all $n$ values does not give
directly. Enumerating the honest positions of the sorted array with
\mathlib{}'s \decl{orderEmbOfFin} and proving the two inequalities $q_t\le f+t\le q_{f+t}$
by upward and downward induction replaces a second sort and a Hall-type matching
argument.

\paragraph{Elaboration costs.} $\R^d$ is \texttt{EuclideanSpace}, a \texttt{PiLp} type, and
two problems recurred. A lambda ascribed type $\R^d$ elaborates with the sup norm of the
underlying function space, not the Euclidean norm, so vectors must be built with
\decl{WithLp.equiv}. And unifying topological structures through \texttt{PiLp} is
expensive: the geometric-median continuity proof needed per-lemma heartbeat budgets, an
irreducible minimizer and coordinatewise continuity arguments.

\section{Executable extraction}\label{sec:extraction}

The rules are specified over $\R$ and are noncomputable. For the trimmed mean we give a
computable kernel over $\mathbb Q$ and prove that, cast to $\R$, it equals the verified
specification (\decl{trimmedMeanScalarRat\_refines}, \decl{trimmedMeanVecRat\_refines}).
The error is zero, because $\mathbb Q\hookrightarrow\R$ is a ring embedding and the sorting
permutation is unchanged by a strictly monotone cast (\decl{sort\_comp\_strictMono}).
Centered clipping is not exactly rational, since the scale $\tau/\norm v$ involves a square
root, but the clipping decision is: $\norm v\le\tau\iff\sum_kv_k^2\le\tau^2$
(\decl{clip\_decision\_rat}). Without clipping the aggregate is the rational centered mean
(\decl{centeredClipRule\_eq\_mean\_of\_noclip}), and given rational $\ell,h>0$ with
$\ell^2\le\sum_kv_k^2\le h^2$ the scale lies in $[\tau/h,\tau/\ell]$
(\decl{clip\_scale\_enclosure}); these are lemmas, not a full interval-arithmetic kernel.
For deployment we also export \texttt{Float} kernels as C symbols. They have no refinement
proof, because \Lean{}'s \texttt{Float} has no proof interface; they are tested differentially
against an independent implementation on fixed inputs, including an attack with values
$10^6$. This is evidence, not proof.

\section{Attack experiments}\label{sec:sim}

The theorems quantify over every attack, so no experiment can confirm them. Experiments show
instead how much room the proved bounds leave against known attacks, and they check that the
bounds are stated correctly. All numbers below come from a script that asserts every proved
per-round bound in every case.

\begin{figure}[tbp]
\centering
\includegraphics[width=\figfull]{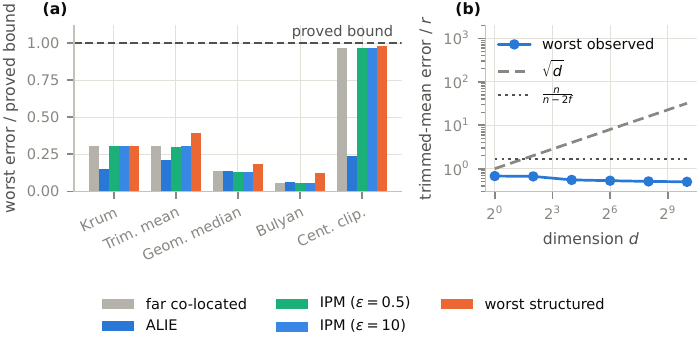}
\caption{(a) Worst per-round error over 30 trials, as a fraction of each rule's proved bound
($n=20$, $f=4$, $d=50$). (b) Worst trimmed-mean error against the dimension, with the
classical bound $\sqrt d\,r$ and the dimension-free bound $\frac{n}{n-2f}r$.}
\label{fig:attacks}
\end{figure}

\paragraph{Per-round errors.} With $n=20$, $f=4$, $d=50$ and honest vectors drawn uniformly
from the ball of radius $r$ around the true gradient, we ran 30 trials of five attacks:
co-located attackers far from the cluster, ALIE~\cite{baruch2019alie}, inner-product
manipulation (IPM) with $\varepsilon\in\{0.5,10\}$~\cite{xie2020ipm}, and a structured
worst-case search over shifts and splits along several directions, attackers inside the
cluster and coordinatewise extremes. Figure~\ref{fig:attacks}(a) shows the worst error as a
fraction of the proved bound. Krum reaches $0.31$ of its separation-free bound, the trimmed
mean $0.40$ of its dimension-free bound, the geometric median $0.18$ and Bulyan $0.13$ (of
$\sqrt d\,r$). Centered clipping, measured against its per-round bound with a coordinatewise
median as center, reaches $0.98$, so that bound is nearly attained.
Figure~\ref{fig:attacks}(b) sweeps the dimension for the trimmed mean under coordinatewise
attacks: the worst error stays between $0.50r$ and $0.68r$ from $d=1$ to $d=1024$, where
$\sqrt d\,r$ reaches $32r$, as the dimension-free bound predicts.

\begin{figure}[tbp]
\centering
\includegraphics[width=\figfull]{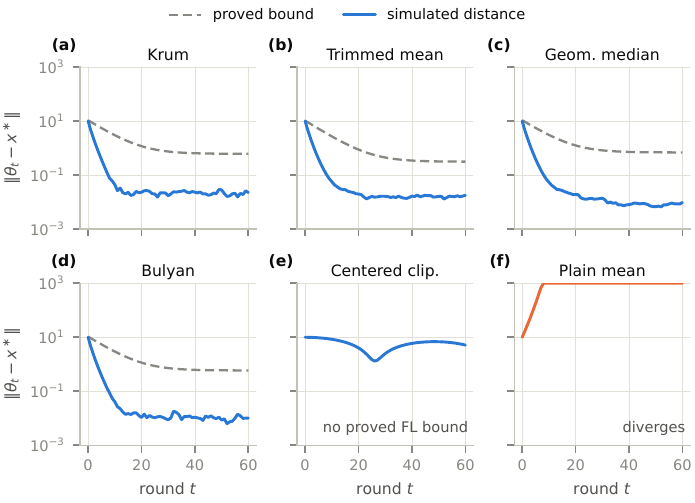}
\caption{Distance to the optimum over 60 rounds under the IPM attack ($n=20$, $f=4$,
$d=10$). Dashed: the bound of Theorem~\ref{thm:master} with each rule's $B$. Centered
clipping uses the previous aggregate as center and has no proved FL bound. The curve of the
plain mean is cut off at $10^3$.}
\label{fig:conv}
\end{figure}

\paragraph{Closed loop.} We ran the FL execution for 60 rounds on the quadratic loss
$\frac12\sum_kh_k(\theta_k-x^\ast_k)^2$ with $d=10$, curvatures from $\mu=1$ to $L=4$, step
$1/L$, a start at distance $10$, honest noise of radius $r=0.1$ and IPM attackers with
$\varepsilon=10$. Every rule with an FL theorem stayed below its proved bound
(Fig.~\ref{fig:conv}), with largest per-round errors between $0.041$ and $0.093$ against
bounds between $0.17$ and $0.37$. Centered clipping with the previous aggregate as center and
a fixed $\tau=2r$ did not converge, consistent with Section~\ref{sec:aggregators}, and the
plain mean diverged.

\section{Evaluation}\label{sec:eval}

\paragraph{Trust base.} \texttt{scripts/\allowbreak AxiomAudit.lean} checks every safe
constant declared in the library's modules (public, private and auxiliary), 734 in
all, and fails unless each depends only on \texttt{propext},
\texttt{Classical.\allowbreak choice} and \texttt{Quot.\allowbreak sound}; a \texttt{sorry}
would appear as \texttt{sorryAx}. The only excluded constants are the compiler's unsafe
code-generation declarations for the \texttt{Float} kernels, which no theorem can reference.
\texttt{Statements.lean}, part of the default build, restates the central claims of this paper
in readable form, closes each with the library theorem, and asserts the trust base of every
headline theorem at build time.
Appendix~\ref{app:audit}%
{} lists every formal claim with the Lean declaration that proves it.
Two files of witnesses instantiate the hypotheses of
the headline theorems on concrete data. For the master theorem, the trimmed-mean FL theorem,
every high-probability theorem and four almost-sure corollaries the instances are
non-degenerate: an active Byzantine client, nonzero noise and, for Theorem~\ref{thm:whp}, an
outcome-dependent attacker and a probability bound strictly between $0$ and $1$.

\paragraph{Size and cost.} The modules described here contain 128 theorems and lemmas and 33
definitions in 21 files and 5{,}067 lines (counted by \texttt{scripts/\allowbreak
decl\_metrics.py}); the whole library has 449 theorems in 57 files and 18{,}230 lines. With
the prebuilt \mathlib{} cache, building all library modules from scratch takes
about a minute and a half on a laptop (10 cores, 24\,GB), with peak memory under 2.1\,GB per \Lean{} process. A syntactic count over
the sources finds that about 15\% of tactic invocations are search or decision procedures
(\texttt{omega}, \texttt{linarith}, \texttt{nlinarith}, \texttt{simp} and similar); the rest
is hand-written proof structure.

\section{Related work}\label{sec:related}

\paragraph{Verified optimization and learning.} \optlib{}~\cite{optlib2025} formalizes
deterministic convex optimization in \Lean{}, and we build on it. In Coq, CertRL~\cite{vajjha2021certrl}
proves convergence of value and policy iteration and Vajjha et al.~\cite{vajjha2022sa}
formalize Dvoretzky's stochastic-approximation theorem; in \Lean{}, Zhang~\cite{zhang2025rl}
proves almost-sure convergence of Q-learning and linear TD through a special case of
Robbins--Siegmund. Recent \Lean{} developments formalize statistical learning
theory~\cite{ai4slt2026} and neural networks~\cite{torchlean2026}. On robust estimation, two
Coq developments came first: Daukantas et al.~\cite{daukantas2021trimming} verify a trimming
algorithm for robust mean estimation, and Affeldt et al.~\cite{affeldt2024robust} a
one-dimensional robust mean estimator under contamination.
Kamm\"uller~\cite{kammuller2026fl} formalizes security of FL
with differential privacy in Isabelle's Insider framework; its subject is attacker advantage, not
aggregation.

\paragraph{Byzantine-robust learning in \Lean{}.}
Several \Lean{} projects mechanized parts of
this theory concurrently with and independently of this work; except where noted, they published
the results below between August and December 2026. On the error of a rule,
\textsf{formal\_podc}~\cite{formalpodc2026} verifies the bounds of Bareilles et
al.~\cite{bareilles2026multikrum} for Krum and MultiKrum, which need no separation and are
relative to the honest variance. Sovereign Mohawk~\cite{mohawk2026} proves that Krum returns an
honest report when the attackers are far enough from the honest clients and, in general, a report
that is honest or within an explicit distance of an honest one. Optimization
Dynamics~\cite{optdyn2026} and Formal Papers~\cite{formalpapers2026}, a large collection of
formalized research papers, prove Minsker's bounds for the geometric median and bounds with a
factor $\sqrt d$ for coordinatewise trimmed means. A development on primal--dual
methods~\cite{fedpd2026} bounds the squared error of a minimum-variance rule by $4f/(n-2f)$ times
the honest variance. LeanSharp~\cite{leansharp2026} had proved in March 2026 that the geometric
median stays bounded while a strict majority of its inputs is fixed, Stat-Lean~\cite{statlean2026}
computes the breakdown point of the one-dimensional trimmed mean, and the Tongji~708A
repositories~\cite{tongji2026} check elementary properties of several rules.

On convergence, Optimization Dynamics derives a linear rate under exact honest gradients for every
rule whose error is a small enough multiple of the honest spread, with the trimmed mean as its
instance. \textsf{formal\_podc} verifies a theorem of Gupta and Vaidya~\cite{gupta2020redundancy} on gradient
descent with a clipping filter when the honest costs are redundant. Formal Papers contains Roberts
and Smyth's theory~\cite{roberts2022resilient} for rules with the resilience property of Blanchard
et al.~\cite{blanchard2017krum}, which it establishes for no rule, and convergence proofs for several
peer-to-peer
algorithms~\cite{kuwaranancharoen2025geometric,kuwaranancharoen2024scalable,peng2021decentralized}.
The almost-sure theorems of Sovereign Mohawk take the one-step descent inequality as a hypothesis.
High-probability guarantees exist when samples or single iterations, rather than whole clients, are
corrupted~\cite{longtails2026,jiang2026clipped}.
In none of these projects did we find (as of December 2026) a dimension-free bound for the trimmed
mean or, with Byzantine clients, an error bound for Bulyan or centered clipping or a
high-probability convergence theorem.

\paragraph{Verified distributed systems.} Velisarios~\cite{rahli2018velisarios} and later work
verify Byzantine consensus protocols; the Byzantine content of FL aggregation is statistical
rather than protocol-level. Veil~\cite{veil2025}
provides SMT-backed transition systems in \Lean{}, a natural home for richer FL protocol
models, and SampCert~\cite{demedeiros2025sampcert} verifies differential-privacy mechanisms in
\Lean{}.

\paragraph{Robustness theory.} The rules and their analyses are due to Blanchard et
al.~\cite{blanchard2017krum}, Pillutla et al.~\cite{pillutla2019rfa} and
Minsker~\cite{minsker2015geometric}, Yin et al.~\cite{yin2018byzantine}, El Mhamdi et
al.~\cite{elmhamdi2018hidden} and Karimireddy et al.~\cite{karimireddy2021learning}. A parallel
line measures robustness by the coefficient $\kappa$ of $(f,\kappa)$-robustness, relative to
the honest variance: Allouah et al.~\cite{allouah2023mixing} prove $\kappa\ge f/(n-2f)$ for
every rule and give separation-free coefficients for a Krum variant and dimension-free ones
for the trimmed mean, and Bareilles et al.~\cite{bareilles2026multikrum} sharpen the analysis of
Krum and MultiKrum; our counting and radius bounds are spread-form counterparts. Tight error bounds under heterogeneity are due to Allouah et
al.~\cite{allouah2023tight}. Our bounds are stated in the spread of the honest inputs, not their
variance; converting them to $\kappa$ form is future work. Here ``verified'' means certified by
a proof assistant, not by zero-knowledge proofs.

\section{Conclusion}\label{sec:conclusion}

\leanfl{} machine-checks per-round guarantees for five Byzantine-robust aggregation rules, a
single convergence argument for the four whose bound is uniform in the round, and an
end-to-end high-probability theorem for random honest gradients under an adaptive adversary.
Mechanizing the statements led to stronger forms of two of them, Krum's bound without
separation and the dimension-free trimmed-mean bound, and
exposed specifications that were false or vacuous, from an unsatisfiable resilience predicate
to a Robbins--Siegmund recurrence that \mathlib{}'s conventions satisfy trivially.

\paragraph{Limitations and future work.} The convergence theorems assume strong convexity or the PL
inequality, the Byzantine set is static, and the almost-sure corollaries assume honest
reports within a vanishing deterministic radius of a common stochastic gradient. Centered
clipping has a per-round guarantee but no FL theorem, since that needs the coupled analysis of
a momentum center. Bulyan is verified in a single-pass form whose bound
does not depend on its selection. Our bounds are stated in the honest spread rather than the
variance. The \texttt{Float} kernels are tested, not proved, and the library is pinned to
\Lean{}~v4.13 through \optlib{}, so newer projects cannot depend on it until it is ported.
Natural next steps are the momentum analysis of centered clipping, a faithful Bulyan,
decreasing-step guarantees under persistent noise, and composition with differential
privacy through SampCert.

\paragraph{Use of AI tools.} Generative AI tools helped with the \Lean{} proofs and with drafting
the text and figures. The authors reviewed and revised all content and take full responsibility
for it. Every result stated as mechanized is checked by \Lean{}'s kernel, however its proof was
written.

\appendix
\Needspace*{14\baselineskip}
\section{Paper--Lean correspondence}\label{app:audit}

Table~\ref{tab:audit} lists every formal claim of this paper with the Lean declaration that
proves it and its module (under \texttt{Lean4FL\slash}). \texttt{Statements.lean} restates the
central ones.

\begin{center}\scriptsize\setlength{\lineskip}{0pt}
\captionhere{table}{Paper--Lean correspondence.\label{tab:audit}}\par\vspace{8pt}
\begin{tabular}{@{}L{0.235\linewidth}L{0.43\linewidth}L{0.24\linewidth}@{}}
\toprule Paper statement & Lean declaration & Module \\ \midrule
Thm.~\ref{thm:master} & \decl{flExecution\_robust\_convergence(\_sq)} &
  \texttt{Convergence\slash ExactAggregation} \\
Finite horizon & \decl{flExecution\_robust\_convergence\_upto} &
  \texttt{Convergence\slash HighProbabilityFL} \\
FL $=$ GD / SGD & \decl{flExecution\_theta\_eq\_gd / \_sgd} &
  \texttt{Convergence\slash ExactAggregation} \\
PL convergence & \decl{flExecution\_pl\_convergence\_tight},
  \decl{strongConvex\_satisfies\_pl} & \texttt{Convergence\slash PLConvergence} \\
\end{tabular}\par
\begin{tabular}{@{}L{0.235\linewidth}L{0.43\linewidth}L{0.24\linewidth}@{}}
Krum, bounded error & \decl{krum\_error\_counting('), counting\_const\_lt\_two},
  \decl{counting\_const\_lt\_two\_iff} &
  \texttt{Convergence\slash KrumCounting} \\
Krum, FL (no separation) & \decl{krum\_fl\_convergence\_counting} &
  \texttt{Convergence\slash KrumCounting} \\
Krum, selection & \decl{krum\_selects\_honest}, \decl{krum\_fl\_convergence\_clustered} &
  \texttt{Aggregators\slash Krum}, \texttt{Convergence\slash KrumConv} \\
\end{tabular}\par
\begin{tabular}{@{}L{0.235\linewidth}L{0.43\linewidth}L{0.24\linewidth}@{}}
Trimmed mean, $\sqrt d$ & \decl{trimmedMeanScalar\_mem\_Icc},
  \decl{trimmedMeanRule\_error\_bound} & \texttt{Aggregators\slash TrimmedMean} \\
Trimmed mean, dimension-free & \decl{trimmedMeanScalar\_sub\_abs\_le},
  \decl{trimmedMeanRule\_error\_bound\_dimfree / \_min} &
  \texttt{Aggregators\slash TrimmedMeanDimFree} \\
Trimmed mean, FL & \decl{trimmedMean\_fl\_convergence\_dimfree} &
  \texttt{Aggregators\slash TrimmedMeanDimFree} \\
\end{tabular}\par
\begin{tabular}{@{}L{0.235\linewidth}L{0.43\linewidth}L{0.24\linewidth}@{}}
GM rule, minimizer & \decl{geomMedianRule\_isMinOn} & \texttt{Aggregators\slash GeomMedian} \\
GM robustness & \decl{geomMedian\_breakdown\_of\_isMinOn} &
  \texttt{Aggregators\slash GeomMedian} \\
GM, per round and FL & \decl{geomMedianRule\_noise\_appended},
  \decl{geomMedian\_fl\_convergence\_appended} & \texttt{Convergence\slash GeomConv} \\
\end{tabular}\par
\begin{tabular}{@{}L{0.235\linewidth}L{0.43\linewidth}L{0.24\linewidth}@{}}
Bulyan & \decl{bulyanSelect\_injective}, \decl{bulyanRule\_error\_bound},
  \decl{bulyan\_fl\_convergence} & \texttt{Aggregators\slash Bulyan} \\
Centered clipping & \decl{centeredClip\_error\_bound}, \decl{ccPrev\_error\_le} &
  \texttt{Aggregators\slash CenteredClipping} \\
Thm.~\ref{thm:whp} & \decl{trimmedMean\_fl\_whp\_event}, \decl{krum\_fl\_whp\_event},
  \decl{fl\_whp\_subgaussian\_event} & \texttt{Convergence\slash HighProbabilityFL} \\
\end{tabular}\par
\begin{tabular}{@{}L{0.235\linewidth}L{0.43\linewidth}L{0.24\linewidth}@{}}
Closed loop, good event, union bound & \decl{flExecution\_closedLoop},
  \decl{bound\_of\_noise\_le}, \decl{prob\_bound\_ge} &
  \texttt{Convergence\slash HighProbabilityFL} \\
Sub-Gaussian vector tail & \decl{tail\_norm\_le\_of\_subgaussian} &
  \texttt{Convergence\slash HighProbabilityFL} \\
a.s.\ corollaries & \decl{aggregate\_fl\_as\_convergence},
  \decl{trimmedMean\_fl\_as\_convergence}, \decl{bulyan\_fl\_as\_convergence},
  \decl{krum\_fl\_as\_convergence\_counting}, \decl{geomMedian\_fl\_as\_convergence} &
  \texttt{Convergence\slash AlmostSure} \\
a.s.\ Byzantine SGD & \decl{sgd\_as\_convergence\_byzantine} &
  \texttt{Prerequisites\slash SGDConvergence} \\
\end{tabular}\par
\begin{tabular}{@{}L{0.235\linewidth}L{0.43\linewidth}L{0.24\linewidth}@{}}
Robbins--Siegmund counterexample & \decl{robbins\_siegmund\_fails\_without\_integrability} &
  \texttt{Prerequisites\slash RobbinsSiegmund\allowbreak Counterexample} \\
Unrestricted resilience refuted & \decl{not\_isByzantineResilient} &
  \texttt{Byzantine\slash Model} \\
Radius-restricted resilience & \decl{IsByzantineResilientWithin},
  \decl{trimmedMean\_isByzantineResilientWithin} &
  \texttt{Byzantine\slash Model}, \texttt{Aggregators\slash TrimmedMean} \\
\end{tabular}\par
\begin{tabular}{@{}L{0.235\linewidth}L{0.43\linewidth}L{0.24\linewidth}@{}}
Measurability (Krum, Bulyan) & \decl{krumScore\_eq\_inf'}, \decl{stronglyMeasurable\_krumRule},
  \decl{stronglyMeasurable\_bulyanRule} & \texttt{Aggregators\slash Krum-, BulyanMeasurable} \\
Measurability (GM) & \decl{stronglyMeasurable\_geomMedianRule} &
  \texttt{Aggregators\slash GeomMedianMeasurable} \\
$\mathbb Q$ trimmed mean & \decl{trimmedMeanScalarRat\_refines},
  \decl{trimmedMeanVecRat\_refines}, \decl{sort\_comp\_strictMono} &
  \texttt{Extraction\slash TrimmedMeanRefinement} \\
Clipping: decision, no clipping, scale & \decl{clip\_decision\_rat},
  \decl{centeredClipRule\_eq\_mean\_of\_noclip}, \decl{clip\_scale\_enclosure} &
  \texttt{Extraction\slash CenteredClipRefinement} \\
\bottomrule
\end{tabular}\par
\end{center}

\end{document}